\documentclass[10pt,journal]{IEEEtran}
\usepackage[T1]{fontenc}
\usepackage[margin=1in]{geometry}
\usepackage{amsmath,amssymb,amsthm,bm,graphicx,booktabs,array,cite}
\usepackage{stfloats,microtype}
\usepackage{etoolbox}
\patchcmd{\subsection}{3.5ex}{2ex}{}{}
\usepackage{algorithm,algpseudocode}
\usepackage[hidelinks]{hyperref}
\newcommand{\C}{\mathbb C}
\newcommand{\R}{\mathbb R}
\newcommand{\ii}{\mathrm i}
\newcommand{\dd}{\mathrm d}
\newcommand{\TV}{\mathrm{TV}}
\newcommand{\tr}{\operatorname{tr}}
\newcommand{\rank}{\operatorname{rank}}
\newcommand{\diag}{\operatorname{diag}}
\newcommand{\vecop}{\operatorname{vec}}
\newcommand{\norm}[1]{\left\lVert#1\right\rVert}
\newcommand{\ip}[2]{\operatorname{Re}\{#1^H#2\}}
\newtheorem{theorem}{Theorem}
\newtheorem{proposition}{Proposition}

\hypersetup{pdftitle={Living Off the Grid: Chebyshev Moment Lifting for Near-Field Communications and Sensing},
pdfauthor={Sajad Daei, Gabor Fodor, Mikael Skoglund}}

\begin{document}
\title{Living Off the Grid: Chebyshev Moment Lifting for Near-Field Communications and Sensing}
\author{Sajad Daei,~\IEEEmembership{Senior Member,~IEEE,}
G\'abor Fodor,~\IEEEmembership{Fellow,~IEEE,}
and Mikael Skoglund,~\IEEEmembership{Fellow,~IEEE}%
\thanks{This work was supported by
the Smart Networks and Services Joint Undertaking under the European
Union's Horizon Europe programme through \mbox{MULTIPLY-6G} (Grant
Agreement No.~101293106) and \mbox{QUEST-6G} (Grant Agreement
No.~101292676). The work of G. Fodor was supported by the Swedish
Foundation for Strategic Research (SSF) through the SAICOM project
under Grant~\mbox{FUS21-0004}.}%
\thanks{S. Daei and M. Skoglund are with KTH Royal
Institute of Technology and Digital Futures, Stockholm,
Sweden (e-mail: sajado@kth.se; skoglund@kth.se).
G. Fodor is with KTH Royal Institute of Technology and
Ericsson Research, Stockholm, Sweden
(e-mail: gaborf@kth.se).}%
\thanks{This paper extends our preliminary work presented
at the 2026 IEEE International Workshop on Signal Processing
and Artificial Intelligence for Wireless Communications
(SPAWC)~\cite{living}.}}
\maketitle
\setlength{\abovedisplayskip}{3pt plus 2pt minus 1.5pt}
\setlength{\belowdisplayskip}{\abovedisplayskip}
\setlength{\abovedisplayshortskip}{0pt plus 2pt}
\setlength{\belowdisplayshortskip}{3pt plus 2pt minus 1pt}
\setlength{\textfloatsep}{9pt plus 3pt minus 2pt}
\setlength{\dbltextfloatsep}{\textfloatsep}
\setlength{\abovecaptionskip}{3pt}
\setlength{\jot}{1.5pt}
\begin{abstract}
Wavefront curvature in the radiating near field allows
large-aperture antenna arrays to infer both range and
direction of arrival at a single carrier frequency.
Exploiting this information for joint channel estimation
and spatial sensing becomes challenging when multiple
propagation paths overlap and the receiver observes only
linear combinations of the antenna signals. We introduce
Chebyshev moment lifting, a gridless framework for
recovering the channel and its individual paths without
prior knowledge of their number. Local Chebyshev expansions
approximate the spherical response at each antenna. In this
representation, a finite set of moments describes the
combined contributions of all paths.
We formulate joint moment estimation as a semidefinite
program while keeping range and direction continuous. We bound the effect of the
approximation on continuous atomic-norm estimation and
establish a sufficient rank condition for tightness of
the semidefinite relaxation under the polynomial model.
To reduce computational complexity, the proposed method
exploits cosine symmetry and uses the measurement residual
to identify the regions that require moment updates.
A dual bound quantifies how much further optimization
could reduce the objective. The recovered channel
initializes a fit of the exact spherical model, with the
path count selected by the Bayesian information criterion.
Numerical results demonstrate accurate channel reconstruction
and localization of angularly separated paths. By concentrating
moment updates on a small fraction of the search domain, the
proposed method enables computationally efficient gridless
estimation even for large-aperture arrays.
\end{abstract}


\section{Introduction}\label{sec:intro}

\IEEEPARstart{A}{} central goal of integrated sensing and
communications is to infer the geometry of the propagation
environment from the same signals used for wireless
communication~\cite{isac,daei2025manyviews}. As antenna arrays
grow, more users fall within the radiating near field, where
wavefront curvature becomes observable across the
aperture~\cite{cui,boundary}. The relative phases at the antennas
then reveal range as well as direction. A single pilot at one
carrier frequency can thus carry information about both the
channel and the geometry of its propagation paths.

Consider two paths arriving from nearly the same direction.
The nearer source produces a more strongly curved wavefront,
but the array observes the sum of both waves. For communication,
an accurate estimate of this sum may suffice. Locating the
sources requires separating their contributions, often from
only a few combinations of the antenna signals and without
knowing how many paths are present.

The difficulty also has a mathematical origin. For a plane
wave incident on a uniform linear array, the phase
increment between adjacent antennas is constant. This
property gives the array response a harmonic structure
that underlies a broad class of gridless estimation
methods~\cite{tang,bhaskar,candes,valiulahi2019two,
daei2025timely}. For a spherical wave, the phase increment
varies along the array and depends jointly on range and
direction. Thus, the same wavefront curvature that
makes spatial ranging possible also removes the harmonic
structure that facilitates continuous direction
estimation. A central challenge is to recover a tractable
mathematical representation while retaining the
range-dependent geometry of spherical wave propagation.

A direct approach is to construct a dictionary of array
responses over a discretized range-angle
domain~\cite{cui}. Since physical paths can occur anywhere
in this domain, their responses generally differ from
those represented in the dictionary. This discrepancy,
commonly referred to as basis mismatch, can degrade
estimation accuracy~\cite{chi2011sensitivity,
chi2020harnessing}. Refining the grid reduces the
mismatch but increases the dictionary size and makes
neighboring responses increasingly similar. The problem
becomes more pronounced as the array aperture grows and
the spatial response varies more rapidly with the path
location.

Several approaches have been developed to address these
challenges. Bayesian dictionary learning adjusts the
candidate path locations during channel
estimation~\cite{bayesoffgrid}. Subspace-based methods
exploit the spatial structure of repeated observations
to extract the physical parameters. For example, Zhang
et al.~\cite{nearfieldmusic} first estimate the arrival
directions and subsequently determine the corresponding
ranges. Our Q-SPARSE method uses quantum phase estimation
to evaluate the overlap between candidate steering vectors
and the signal subspace~\cite{qsparse}. Wu
et al.~\cite{gridlessmixed} exploit fourth-order statistics
to estimate range and direction jointly. Continuous
parameter estimation has also been studied in
delay-Doppler sensing with unknown input
waveforms~\cite{sayyari2021blind} and multiple observations
of a known probing signal~\cite{safari2021shifts}.
The problem considered here requires both spatial
coordinates to be inferred from a single coherent set
of combined antenna measurements at a fixed carrier
frequency.

A large aperture can require a detailed model of the array
response even when only a few paths contribute to the channel.
We can build this model in advance. For each new observation,
the challenge is to identify where to concentrate the computation.

We develop this idea through \emph{Chebyshev moment
lifting}. We approximate the spherical array response
locally in inverse range and direction using Chebyshev
polynomials. Their cosine representation provides a
harmonic description in transformed coordinates while
preserving the continuous physical parameters. The
contributions of all paths within a region can then be
expressed through a finite set of moments. This allows
us to estimate the channel before determining how many
paths are present or where they are located.

\subsection{Contributions and Key Differences With Prior Work}

Xi and Yang~\cite{xiyang} combine a discrete chirp rate (DCR)
subspace with atomic norm minimization (ANM). We call their
method DCR-ANM. Its original extraction step takes the path
count as input and estimates one range per recovered direction.
Paths at a common bearing can thus contribute to a single
angular component.

Our range-indexed methods allow continuous directions on a
range grid~\cite{curvature,nearfieldtheory,daei2026structuredprimaladmm}.
Our SPAWC paper~\cite{living} made both coordinates continuous
by combining local Fourier fits of the Fresnel model in
inverse range into one global expansion. A single moment
matrix covered the entire search region.

Our key advance is to retain a separate moment matrix for
each patch in inverse range and direction. On each patch,
we approximate the spherical response of every antenna
directly, including amplitude variations when needed.
All patches share one measurement residual. We can therefore
update the moments on selected patches and still bound the
gap to the optimum over the entire search region.

The main contributions of this paper are as follows:

\begin{itemize}

\item \textbf{Gridless channel estimation:}
Each Chebyshev moment sums the path gains weighted by a
basis function at the path locations. Paths at a common
bearing can have different weights because the basis also
depends on range. One semidefinite program (SDP) fits the
moments of all patches without specifying the path count.

\item \textbf{Approximation error and SDP tightness:}
We bound the effect of the approximation on the measurements
and the optimal value of continuous atomic-norm estimation.
We give a sufficient rank condition for the SDP to attain the
continuous optimum for the polynomial model~\cite{yang}.
A uniform approximation bound also yields a lower bound
on the spherical optimum without this rank condition.

\item \textbf{Efficient moment estimation:}
Cosine symmetry splits each matrix constraint into four
smaller ones without changing the optimum. We update the
moments on patches selected by their correlation with the
measurement residual and bound the remaining error in the
full SDP objective.

\end{itemize}

The estimated channel initializes a fit of the exact spherical
model. We select the path count using the Bayesian information
criterion (BIC). For comparison, we adapt DCR-ANM to use the
same criterion and evaluate channel and location errors separately.

\subsection{Notation}
Bold lowercase and uppercase letters denote vectors and matrices.
$\R$ and $\C$ denote the real and complex fields. Superscripts
$T$, $H$, and $\dagger$ denote the transpose, conjugate transpose,
and Moore--Penrose inverse. We use $\|\cdot\|_1$ and $\|\cdot\|_2$
for the vector $\ell_1$ and $\ell_2$ norms and $\|\cdot\|_2$ for
the matrix spectral norm. We write $\tr$ for the trace
and $\diag(\bm x)$ for the diagonal matrix with diagonal $\bm x$.
$\bm X\succeq0$ denotes positive semidefiniteness and
$\|\mu\|_{\TV}$ the total variation norm of a complex measure $\mu$.

\subsection{Roadmap}

Sections~\ref{sec:model}-\ref{sec:moment} develop the array model,
Chebyshev representation, and moment SDP. Sections~\ref{sec:solver}
and~\ref{sec:readout} describe the proposed method and path estimation.
Sections~\ref{sec:results} and~\ref{sec:conclusion} give the results
and conclusions. Proofs are included in the appendices.

\section{Near-Field Measurement Model}\label{sec:model}
\subsection{Single-Frequency Array Model}
Consider a calibrated linear array of $N$ antennas at positions $x_n$,
$n=0,\ldots,N-1$. We measure position and range from the same origin.
Let $f_c$ denote the carrier frequency and $c_0$ the propagation speed.
The wavelength is $\lambda_c=c_0/f_c$ and the wavenumber is
$k_c=2\pi/\lambda_c$. A source at range $r>0$ and angle $\theta$ to the
array axis has direction cosine $u=\cos\theta$. For a spherical wave,
$r$ is the distance from the origin to the wavefront center.
With $\chi\in\{0,1\}$ and $\ii^2=-1$, the distance $R_n$ to antenna
$n$ and its response $a_n$ relative to the origin are
\begin{align}
R_n(r,u)&:=\sqrt{r^2+x_n^2-2rx_nu},\label{eq:distance}\\
a_n(r,u)&:=\left(\frac{r}{R_n(r,u)}\right)^\chi
e^{-\ii k_c(R_n(r,u)-r)}.
\label{eq:physicalatom}
\end{align}
The phase-only model (K1, $\chi=0$) assumes equal amplitudes across
the array~\cite{cui}. The second model (K3, $\chi=1$) retains the
relative amplitude $r/R_n$ due to spherical spreading~\cite{boundary}.

Let $\bm a(r,u)=[a_0(r,u),\ldots,a_{N-1}(r,u)]^T$ denote the atom
for a unit-gain path. We model the channel as a sum of $L$ paths
at locations $(r_\ell,u_\ell)$~\cite{cui,xiyang}. The complex gain
$c_\ell$ includes the attenuation and phase of path $\ell$ at the
origin. A known matrix
$\bm B\in\C^{M\times N}$ combines their signals into $M$ simultaneous
outputs with a common phase reference. Let $\sigma^2$ be the variance
per complex output and $\bm I_M$ the identity of order $M$. With circular
Gaussian noise $\bm w\sim\mathcal{CN}(\bm0,\sigma^2\bm I_M)$, the channel
$\bm h\in\C^N$ and the measurements $\bm y\in\C^M$ satisfy
\begin{align}
\bm h&=\sum_{\ell=1}^{L}c_\ell\bm a(r_\ell,u_\ell),\nonumber\\
\bm y&=\bm B\bm h+\bm w.
\label{eq:measurement}
\end{align}
We assume independent noise at the receiver outputs.
When $M<N$, the measurements are compressed. Spatially white noise at the antennas
would yield an output covariance proportional to $\bm B\bm B^H$.
When this covariance is nonsingular, we can whiten the noise by
applying the same transform to $\bm y$ and $\bm B$~\cite{cui}.

The search box is $\Omega=[r_{\min},r_{\max}]\times[u_{\min},u_{\max}]$,
where $r_{\max}>r_{\min}>\max_n|x_n|$ and
$-1<u_{\min}<u_{\max}<1$. With unrestricted complex gains, the
plane-wave response $a_n^{\rm PW}(u)=e^{\ii k_c x_nu}$ gives the same
relative phases at every range~\cite{boundary}. Wavefront
curvature makes the relative phases range dependent. Given
$\bm y$, $\bm B$, $\Omega$, the array response, and the noise
variance, we seek $\bm h$, $L$, and the gains and locations
of the individual paths.

\subsection{Inverse Range as a Representation Coordinate}
At large range, the two distances in $R_n-r$ are nearly equal.
Writing $\xi=1/r$ lets us evaluate their difference directly. Define
\begin{align}
d_n(\xi,u)&=\sqrt{1-2x_nu\xi+x_n^2\xi^2},\\
\Delta_n(\xi,u)&=\frac{x_n^2\xi-2x_nu}{d_n(\xi,u)+1}.
\label{eq:stablephase}
\end{align}
Here $d_n=R_n/r$ and $\Delta_n=R_n-r$, so
$a_n=d_n^{-\chi}e^{-\ii k_c\Delta_n}$ tends to the plane-wave response
as $\xi\to0$. The Fresnel expansion~\cite{cui,xiyang},
\begin{equation}
\Delta_n=-x_nu+\tfrac12x_n^2(1-u^2)\xi+O(\xi^2),
\label{eq:fresnel}
\end{equation}
shows that the leading curvature term is linear in inverse range.
We therefore use $\xi$ to represent the response while evaluating the
exact path difference in~\eqref{eq:stablephase}.

\section{Local Chebyshev Representation}\label{sec:cheb}

\subsection{Adaptive Local Polynomials}
Even at large ranges the phase $k_c x_nu$ can vary rapidly across the
angular interval. To keep the polynomial degrees low, we cover
$[1/r_{\max},1/r_{\min}]\times[u_{\min},u_{\max}]$ by $J$ closed rectangular
patches $\mathcal P_j$ with disjoint interiors.
With midpoints $\bar\xi_j,\bar u_j$ and half-widths $h_{\xi,j},h_{u,j}$,
the local coordinates $s,v\in[-1,1]$ satisfy
\begin{equation}
\xi=\bar\xi_j+h_{\xi,j}s,~ u=\bar u_j+h_{u,j}v,~ r=1/\xi.
\label{eq:patchmap}
\end{equation}
Let $\bm a_j(s,v)=\bm a(r,u)$ denote the exact spherical response
in~\eqref{eq:physicalatom}. With $T_p(s)=\cos(p\arccos s)$, we use
the Chebyshev approximation of degree $P$ in inverse range and $Q$
in direction,
\begin{equation}
\widetilde{\bm a}_j(s,v)=
\sum_{p=0}^{P}\sum_{q=0}^{Q}\bm c_{j,pq}T_p(s)T_q(v).
\label{eq:chebpoly}
\end{equation}
We compute $\bm c_{j,pq}\in\C^N$ by a separable cosine transform
of the exact responses at $2(P+1)$ by $2(Q+1)$ Chebyshev-Gauss
nodes, retaining degrees up to $P,Q$. This also works for nonuniform
arrays. We test relative error at separate nodes, including the edges.
If the target is exceeded, we bisect along the coordinate with the
larger variation per retained term. We estimate variation by the
derivative norm at the patch center times the coordinate width.

Since paths can lie between nodes, we consider the largest
approximation error over the entire patch,
\begin{equation}
\epsilon_j=\sup_{(s,v)\in[-1,1]^2}
\norm{\bm a_j(s,v)-\widetilde{\bm a}_j(s,v)}_2.
\label{eq:uniformerror}
\end{equation}
The next result accounts for both the omitted terms and the errors
in the retained coefficients.

\begin{proposition}\label{prop:analytic}
Suppose $\bm a_j$ extends analytically to a product of Bernstein
ellipses with parameters $\rho_s,\rho_v>1$ and has Euclidean norm
at most $H$ there. For exact Chebyshev coefficients
$\bm c^\star_{j,pq}$, let
$\eta=\sum_{p=0}^{P}\sum_{q=0}^{Q}\norm{\bm c_{j,pq}-\bm c^\star_{j,pq}}_2$.
Then
\begin{equation}
\epsilon_j\leq\eta+
\frac{4H\big(\rho_s^{-(P+1)}+\rho_v^{-(Q+1)}\big)}
{(1-\rho_s^{-1})(1-\rho_v^{-1})}.
\label{eq:ellipsebound}
\end{equation}
For both K1 and K3, the Chebyshev-Gauss construction in exact
arithmetic gives geometric convergence on each fixed patch,
\[
\widetilde{\bm a}_j(s,v)
\xrightarrow[P,Q\to\infty]{\text{uniformly}}
\bm a_j(s,v)=\bm a(r,u).
\]
\end{proposition}

This convergence holds throughout each fixed patch, including
between nodes (\hyperlink{proof:analytic}{Appendix~\ref*{app:perturbation}}).
It concerns the array response. Section~\ref{sec:moment}
addresses tightness of the SDP separately.

To bound the error at the degrees used in the experiments without
estimating $H,\rho_s,\rho_v$, we use real derivatives.
Let $E_{\rm mesh}$ be the largest sampled norm of
$\bm e_j^{\rm app}=\bm a_j-\widetilde{\bm a}_j$ on a rectangular
mesh including the edges. For spacings $\Delta_s,\Delta_v$
and uniform bounds $L_{ss},L_{vv}$ on the norms of its
second derivatives in $s,v$, respectively,
\begin{equation}
\epsilon_j\leq E_{\rm mesh}+\tfrac18\big(\Delta_s^2 L_{ss}+\Delta_v^2 L_{vv}\big).
\label{eq:mesherror}
\end{equation}
We evaluate~\eqref{eq:mesherror} in floating point using the
derivative bounds in Appendix~\ref{app:perturbation}.
For a fixed array, carrier, response law, and search region,
the same coefficients serve all combiners and path configurations.

\subsection{From Polynomials to Harmonic Atoms}
To represent any number of paths by a vector of fixed length, we use
$T_p(\cos\alpha)=\cos(p\alpha)$. Writing cosines as harmonics lets us
sum their values over paths. Set $\alpha=\arccos s$, $\beta=\arccos v$,
$F_s=2P+1$, $F_v=2Q+1$, and $D=F_sF_v$. For $p=-P,\ldots,P$,
$q=-Q,\ldots,Q$, with $p$ varying fastest, the unit-norm atom is
\begin{equation}
[\bm f(\alpha,\beta)]_{p,q}
=D^{-1/2}e^{\ii(p\alpha+q\beta)}.
\label{eq:fourieratom}
\end{equation}
The matrix $\bm D_P\in\R^{(P+1)\times F_s}$ selects frequency zero
in row zero and averages frequencies $p,-p$ in row $p>0$.
Define $\bm D_Q$ similarly. With the coefficients of~\eqref{eq:chebpoly}
in the columns of $\bm C_j^{\rm pol}$ in the same order, the Kronecker
product $\otimes$ gives
\begin{equation}
\bm C_j=\sqrt D\,\bm C_j^{\rm pol}(\bm D_Q\otimes \bm D_P),~
\widetilde{\bm a}_j=\bm C_j\bm f(\alpha,\beta).
\label{eq:harmonicmap}
\end{equation}
The factor $\sqrt D$ restores the physical response scale. All four
sign choices map to $(s,v)=(\cos\alpha,\cos\beta)$. Folding the
angles into $[0,\pi]$ keeps opposite patch endpoints distinct.

On the local square, let $\mu_j$ place each path gain at
its $(s,v)$ coordinates. We assign a physical path on a shared
edge to one patch by a fixed rule. For distinct locations the
total variation is the sum of gain magnitudes. With $\bm f$
evaluated at $(\arccos s,\arccos v)$, define
\begin{equation}
\bm z_j=\int\bm f\,\dd\mu_j,~
\widetilde{\bm h}=\sum_j\bm C_j\bm z_j,~
\bm A_j=\bm B\bm C_j.
\label{eq:liftedchannel}
\end{equation}
Write $\|\mu\|_{\TV}=\sum_j\|\mu_j\|_{\TV}$ for
$\mu=(\mu_1,\ldots,\mu_J)$. The optimization retains both patch
labels on a shared edge because the polynomial fits may differ.
All patches share one measurement residual.

\subsection{How Representation Error Reaches the Receiver}
At the receiver, approximation errors add with the path gains and
pass through the combiner. Set $\epsilon=\max_j\epsilon_j$,
$\delta=\|\bm B\|_2\epsilon$, and $t=\|\mu\|_{\TV}$. Let $\mathcal A\mu=\sum_j\int\bm a_j\,\dd\mu_j$ and let
$\widetilde{\mathcal A}\mu$ use the polynomial responses. Then
\begin{equation}
\norm{\bm B(\mathcal A-\widetilde{\mathcal A})\mu}_2\leq\delta t.
\label{eq:measurementerror}
\end{equation}
The bound scales with total gain magnitude even when strong paths
nearly cancel.
The atomic norm of a channel is the least total variation of a
measure that synthesizes it~\cite{candes,chandrasekaran2012convex}.
The regularization parameter $\lambda>0$ balances data fidelity
and sparsity in the continuous atomic-norm objective
\begin{equation}
F(\mu)=\tfrac12\norm{\bm y-\bm B\mathcal A\mu}_2^2+\lambda\norm{\mu}_{\TV}.
\label{eq:physicalobjective}
\end{equation}
Let $\widetilde F$ use $\widetilde{\mathcal A}$ in place of $\mathcal A$. For any path measure,
\begin{equation}
|F(\mu)-\widetilde F(\mu)|
\leq\delta t\norm{\bm y-\bm B\mathcal A\mu}_2+\tfrac12\delta^2t^2.
\label{eq:objectiveerror}
\end{equation}
The two fits may choose different measures. To compare their
optimal values, set $p_{\rm phys}=\min F$, $p_{\rm app}=\min\widetilde F$,
and $R=\|\bm y\|_2^2/(2\lambda)$. Then
\begin{equation}
|p_{\rm phys}-p_{\rm app}|
\leq\delta R\norm{\bm y}_2+\tfrac12\delta^2R^2.
\label{eq:valuebound}
\end{equation}
Appendix~\ref{app:perturbation} derives these bounds and compares
the two optimal predictions. We next replace optimization over
measures by a finite problem in the moments.

\section{Coupled Moment Recovery}\label{sec:moment}

\subsection{The Finite Semidefinite Program}
The polynomial fit depends on the path measure only through its
moments and total variation. To model the latter with a matrix
penalty, we introduce one real moment $m_j[a,b]$ per absolute
lag $(a,b)$ of the harmonic indices.
Stack these in $\bm m_j\in\R^D$, with $a=0,\ldots,2P$ varying
fastest and $b=0,\ldots,2Q$. Two-level Toeplitz matrices also arise in multidimensional
super-resolution~\cite{yang,bayatRadarADMM}. Here, cosine
symmetry allows us to use absolute lags in both
coordinates. We define
\begin{equation}
[\mathcal T(\bm m_j)]_{(p,q),(p',q')}
=m_j[|p-p'|,|q-q'|].
\label{eq:momentmap}
\end{equation}
Write $\bm T_j=\mathcal T(\bm m_j)$, with trace $Dm_j[0,0]$.
In the relaxation, $\bm z_j\in\C^D$ is a variable constrained by
the block matrix below. With $\tau_j\in\R$, the cost of patch $j$
is $(\tr\bm T_j+\tau_j)/2$. The resulting SDP is
\begin{align}
p_{\rm SDP}=\min_{\bm z_j,\bm m_j,\tau_j}\;&
\tfrac12\norm{\bm y-\sum_j\bm A_j\bm z_j}_2^2\nonumber\\
&+\tfrac\lambda2\sum_j\big(Dm_j[0,0]+\tau_j\big)\nonumber\\
\text{s.t. }&
\begin{bmatrix}\bm T_j&\bm z_j\\\bm z_j^H&\tau_j\end{bmatrix}
\succeq0,\quad j=1,\ldots,J.
\label{eq:sdp}
\end{align}
The finite SDP may have a lower optimum than the continuous
fit. The next result identifies a condition on the optimal
moment matrices under which the two values agree.

\begin{theorem}\label{thm:relaxation}
Let $p_{\rm app}$ be the continuous measure minimum using the Chebyshev atoms. Then $p_{\rm SDP}\leq p_{\rm app}$. Equality holds if an optimum of~\eqref{eq:sdp} has, for every nonzero moment matrix, a Vandermonde decomposition of the form
\begin{equation}
\bm T_j=\sum_{k}w_{jk}\bm f(\alpha_{jk},\beta_{jk})
\bm f(\alpha_{jk},\beta_{jk})^H,
\label{eq:representable}
\end{equation}
where $w_{jk}>0$ and $(\alpha_{jk},\beta_{jk})\in[0,2\pi)^2$. A sufficient condition for this decomposition is
$\rank(\bm T_j)<\min(F_s,F_v)$ for every nonzero block~\cite{yang}.
\end{theorem}

Each angle pair maps to $(s,v)=(\cos\alpha_{jk},\cos\beta_{jk})$
(\hyperlink{proof:relaxation}{Appendix~\ref*{app:representation}}).
Several pairs may map to the same location. The rank condition
applies to a full SDP optimum. It guarantees equality of optimal
values, but does not imply unique paths or convergence of a
fixed number of iterations.

\subsection{A Dual View of the Approximation}
To assess a finite iterate, we need a lower bound on $p_{\rm SDP}$.
A feasible dual point provides one. The SDP
attains its minimum with strong duality, and the
optimal dual vector $\bm q^\star$ equals the measurement residual
$\bm y-\sum_j\bm A_j\bm z_j^\star$.
For any $\bm q\in\C^M$, put $\bm g_j=\bm A_j^H\bm q$. Each patch has a Hermitian dual matrix $\bm H_j\in\C^{D\times D}$. For matrices we use $\langle \bm X,\bm Y\rangle:=\operatorname{Re}\tr({\bm X}^H {\bm Y})$. With $\mathcal T^*$ the adjoint in this inner product, the dual is
\begin{align}
\max_{\bm q,\bm H_j}\;&\mathcal D(\bm q):=\ip{\bm y}{\bm q}-\tfrac12\norm{\bm q}_2^2\nonumber\\
\text{s.t. }&
\begin{bmatrix}\bm H_j&-\bm g_j/2\\-\bm g_j^H/2&\lambda/2\end{bmatrix}\succeq0,\nonumber\\
&\mathcal T^*(\bm H_j)=\tfrac\lambda2\mathcal T^*(\bm I_D),
\quad j=1,\ldots,J.
\label{eq:dual}
\end{align}
The adjoint sums the real parts of entries sharing a lag. Every feasible dual point satisfies
\begin{equation}
\sup_{s,v\in[-1,1]}|\widetilde{\bm a}_j(s,v)^H\bm B^H\bm q|\leq\lambda.
\label{eq:approxcorr}
\end{equation}
Define the normalized dual polynomial on patch $j$ by
\begin{equation}
\Psi_j(s,v)=\frac{\widetilde{\bm a}_j(s,v)^H\bm B^H\bm q}{\lambda}.
\label{eq:dualpoly}
\end{equation}
Its magnitude is at most one for a feasible $\bm q$. Peaks indicate
strong correlation, which motivates our patch selection rule.
To transfer this bound to the spherical model, we must account
for the approximation error.

\begin{proposition}\label{prop:dualtransfer}
If $\epsilon$ is a valid uniform error in~\eqref{eq:uniformerror} and $\bm q$ is feasible in~\eqref{eq:dual} for some $\{\bm H_j\}$, then
\begin{equation}
\sup_{(r,u)\in\Omega}|\bm a(r,u)^H\bm B^H\bm q|
\leq\lambda+\delta\norm{\bm q}_2.
\label{eq:dualerror}
\end{equation}
Consequently $\bm q_{\rm ph}=\lambda\bm q/(\lambda+\delta\norm{\bm q}_2)$ is dual feasible for~\eqref{eq:physicalobjective}.
\end{proposition}

For any fitted path measure $\mu$, this gives
$\mathcal D(\bm q_{\rm ph})\leq p_{\rm phys}\leq F(\mu)$. The difference
bounds the possible improvement in the regularized spherical objective
(\hyperlink{proof:dualtransfer}{Appendix~\ref*{app:representation}}).

\section{Proposed Method}\label{sec:solver}
Each patch in~\eqref{eq:sdp} contributes a matrix constraint.
The proposed method first reduces its size by symmetry, preserving the
optimum. It then approximates the full solution by updating only
the patches selected from the data.

\subsection{Reducing the Matrix Constraints by Symmetry}
Each frequency axis splits into vectors that are unchanged
(even) or negated (odd) under reversal.
Let the columns of $\bm E_P,\bm O_P$ be orthonormal bases of the even and odd subspaces of the $2P+1$ indices. Define $\bm E_Q,\bm O_Q$ similarly and set
\begin{equation}
\begin{aligned}
\bm S_0&=\bm E_Q\otimes \bm E_P,&\bm S_1&=\bm O_Q\otimes \bm E_P,\\
\bm S_2&=\bm E_Q\otimes \bm O_P,&\bm S_3&=\bm O_Q\otimes \bm O_P.
\end{aligned}
\label{eq:paritybases}
\end{equation}
To reduce the number of variables, consider restricting
$\bm z_j$ to the even-even subspace. Write
$\bm z_j=\bm S_0\bm\zeta_j$, where $\bm\zeta_j\in\C^{n_0}$ and
$n_0=(P+1)(Q+1)$. The next result shows that this restriction
preserves the optimum.

\begin{proposition}\label{prop:parity}
Problem~\eqref{eq:sdp} is equivalent to imposing, for each patch,
\begin{equation}
\begin{bmatrix}\bm S_0^T\bm T_j\bm S_0&\bm\zeta_j\\
\bm\zeta_j^H&\tau_j\end{bmatrix}\succeq0,\quad
\bm S_b^T\bm T_j\bm S_b\succeq0\ (b=1,2,3).
\label{eq:reducedcones}
\end{equation}
The four cone orders are
\begin{equation}
(P+1)(Q+1)+1,\quad(P+1)Q,\quad P(Q+1),\quad PQ.
\label{eq:coneorders}
\end{equation}
\end{proposition}

At $(P,Q)=(6,4)$ one matrix of order 118 becomes four of orders $36,28,30,24$.
Only the first block is complex
(\hyperlink{proof:parity}{Appendix~\ref*{app:solverproofs}}).
The alternating direction method of multipliers
(ADMM)~\cite{boyd,bayatRadarADMM} alternates a joint least-squares
step with projections that set negative eigenvalues to zero.
We process equal-sized blocks across patches together.

\subsection{Selecting Patches From the Residual}
Suppose the current channel estimate leaves a residual $\bm r$ in
measurement space. A path missing from the fit may have a large
correlation with $\bm r$. For a mesh $\mathcal G$ on the local
square, we score patch $j$ by
\begin{equation}
\pi_j(\bm r)=\max_{(s,v)\in\mathcal G}
|\widetilde{\bm a}_j(s,v)^H\bm B^H\bm r|.
\label{eq:screen}
\end{equation}
We use $4(P+1)$ and $4(Q+1)$ Chebyshev-Gauss nodes plus both
endpoints on each axis. All patches share the same table of
basis values. The mesh selects the active set $\mathcal W$
without restricting path locations to the mesh.

\begin{algorithm}[!t]
\caption{Proposed method for a noisy acquisition}\label{alg:proposed}
\small
\begin{algorithmic}[1]
\Require $\bm y,\bm B,\Omega$, array model $\bm a$, patch maps
$\{\bm C_j\}$, $\lambda>0$, and $\sigma^2>0$.
\State Form $\bm A_j=\bm B\bm C_j$ and compute $\pi_j(\bm y)$ for all $j$.
\State Let $\mathcal W$ index the $\min(8,J)$ largest scores.
\For{$i=1,2,3$}
  \State Apply 100 ADMM updates on $\mathcal W$ using
  Appendix~\ref{app:admm}. Keep all other moments at zero.
  \State $\widehat{\bm h}_0\gets\sum_{j\in\mathcal W}\bm C_j\bm z_j$,\quad
  $\bm r\gets\bm y-\bm B\widehat{\bm h}_0$.
  \State $\mathcal I\gets\{j\notin\mathcal W:\pi_j(\bm r)>1.001\lambda\}$.
  \State \textbf{if} $\mathcal I=\varnothing$ or $i=3$ \textbf{then break}
  \State Add up to eight indices from $\mathcal I$ with largest
  $\pi_j(\bm r)$ to $\mathcal W$. Retain the previous iterates.
\EndFor
\State Report the full SDP gap bound in~\eqref{eq:relgap}.
\State Starting from $\widehat{\bm h}_0$, fit the paths and select their
count by~\eqref{eq:bic}. Return the fitted channel and paths.
\end{algorithmic}
\end{algorithm}

A weak path may emerge after a stronger path has been fitted.
We apply the threshold to the current residual, which need
not be dual feasible. The mesh can also miss peaks. We
therefore assess optimality separately.

\subsection{Cost of Moment Estimation}
Let $w=|\mathcal W|$ and let $D_b$ denote the four orders
in~\eqref{eq:coneorders}. With the linear system factored, one
ADMM update costs
\begin{equation}
O\!\left(Mwn_0+M^2+w\sum_{b=0}^3 D_b^3\right)
\label{eq:complexity}
\end{equation}
and the cone variables occupy $O(w\sum_b D_b^2)$ memory.
Forming the Gram matrix costs $O(M^2wn_0)$ per round.
Factoring the system costs $O(M^3)$ at the start of a round
and when the ADMM penalty changes. The three rounds use at most
8, 16, and 24 patches, respectively. Thus at most 4800 individual
patch updates are needed per acquisition.

For a new combiner, forming all $\bm A_j$ by dense multiplication
costs $O(MNJD)$ and storing them takes $O(MJD)$ entries. With
$S=|\mathcal G|$ samples per patch, a scan costs
$O(J[MD+Dn_0+Sn_0])$ and sorting costs $O(J\log J)$. Thus each
scan covers all $J$ patches, while the repeated projections in
\eqref{eq:complexity} involve only $w$.

\subsection{Bounding the Error After the Last Update}
The sampled correlation tests individual paths, whereas the dual
constraint covers all feasible moment blocks. To check a patch,
we need the largest correlation $\operatorname{Re}(\bm q^H\bm A_j\bm z_j)$
over blocks with $(\tr\bm T_j+\tau_j)/2\leq1$. We call this
quantity the \emph{patch gauge}. Normalizing a nonzero moment
matrix to unit diagonal gives the set of lags
\begin{equation}
\mathcal V=\{\bm v\in\R^D:v_0=1,\ \mathcal T(\bm v)\succeq0\}.
\label{eq:vset}
\end{equation}
Here $v_0$ is the zero lag, and $\bm e_i$ denotes the coordinate
vector for lag $i$ in the stacked ordering.

\begin{theorem}\label{thm:patchgauge}
For $\bm g_{j0}=\bm S_0^T\bm g_j$, define the nonnegative gauge
\begin{equation}
\rho_j(\bm q)^2=\frac1D\max_{\bm v\in\mathcal V}
\bm g_{j0}^H\bm S_0^T\mathcal T(\bm v)\bm S_0\bm g_{j0},
\quad\rho_j\geq0.
\label{eq:patchgauge}
\end{equation}
The dual~\eqref{eq:dual} equivalently maximizes $\mathcal D(\bm q)$ subject to $\rho_j(\bm q)\leq\lambda$ for every patch. Also,
\begin{equation}
\rho_j(\bm q)\leq \bar\rho_j(\bm q):=\norm{\bm g_j}_1/\sqrt D.
\label{eq:l1bound}
\end{equation}
\end{theorem}

The bounds $\pi_j(\bm q)\leq\rho_j(\bm q)\leq \bar\rho_j(\bm q)$ serve
different purposes. The lower bound guides patch selection.
The upper bound checks the entire patch, including points
between mesh samples.
\hyperlink{proof:patchgauge}{Appendix~\ref*{app:solverproofs}}
derives both bounds and a tighter one for Fig.~\ref{fig:dualreadout}.

Let $U$ be the objective of a feasible primal solution on
$\mathcal W$ and let $\bm q_{\mathcal W}$ be feasible for the
restricted dual. For each omitted patch, choose
$s_j\geq\rho_j(\bm q_{\mathcal W})$. We use
$s_j=\bar\rho_j(\bm q_{\mathcal W})$ in Algorithm~\ref{alg:proposed}. Set
\begin{equation}
\gamma=\min\left\{1,\frac{\lambda}{\max_{j\notin\mathcal W}s_j}\right\},
\quad \bm q_{\rm all}=\gamma\bm q_{\mathcal W},
\label{eq:dualscale}
\end{equation}
with $\gamma=1$ for an empty omitted set or zero maximum.

\begin{theorem}\label{thm:working}
The full optimum lies between the scaled dual value and the restricted primal value,
\begin{equation}
\mathcal D(\bm q_{\rm all})\leq p_{\rm SDP}\leq U.
\label{eq:fullbounds}
\end{equation}
If the restricted primal and dual are optimal and every omitted gauge at $\bm q_{\mathcal W}$ is at most $\lambda$, the restricted primal is a full optimum.
\end{theorem}

The bound covers both further iterations and additional patches
(\hyperlink{proof:working}{Appendix~\ref*{app:solverproofs}}).
To restore primal feasibility
we shift the moment diagonals and $\tau_j$, preserving the channel.
We enforce~\eqref{eq:dual} on $\mathcal W$ before scaling. With
$L_{\rm bd}$ the lower bound after rounding allowances, we report
\begin{equation}
g_{\rm rel}=\frac{\max\{0,U-L_{\rm bd}\}}
{\max\{|U|,|L_{\rm bd}|,\epsilon_{\rm tiny}\}},
\label{eq:relgap}
\end{equation}
where $\epsilon_{\rm tiny}$ is the smallest positive
normalized floating-point number. The gap concerns
the SDP objective only. The proposed method passes every
finite channel estimate to the path fit.

\section{Estimating the Paths and Their Number}\label{sec:readout}
\subsection{Sequential Spherical Fitting}\label{sec:sequential}
Several dual peaks may correspond to one arrival. We therefore
fit models with increasing numbers of paths. Let $K$ be the
number of paths in the model being fitted. For $K=1$, we choose
the grid point maximizing $|\bm a^H\widehat{\bm h}_0|/\|\bm a\|_2$,
where $\bm a=\bm a(r,u)$. For $K\geq2$, let $\bm r_{K-1}$ be
the measurement residual after fitting $K-1$ paths. We retain
their locations and add the grid point maximizing
$|\bm a^H\bm B^H\bm r_{K-1}|/\|\bm B\bm a\|_2$.
We jointly refine all $K$ locations from this single start.

Let $Z$ list the $K$ candidate locations in $\Omega$. Denote by
$\bm G(Z)$ the matrix with columns $\bm B\bm a(r_k,u_k)$.
For fixed $Z$, we eliminate the gains by least squares and obtain
\begin{equation}
\widehat{\bm c}(Z)=\bm G(Z)^\dagger\bm y,~
\mathcal L(Z)=\tfrac12\norm{\bm y-\bm G(Z)\widehat{\bm c}(Z)}_2^2.
\label{eq:vp}
\end{equation}
Variable projection~\cite{golub} recomputes the gains at each step.
We scale inverse range and direction cosine to their search intervals
and use analytic derivatives and damped least-squares steps.

Extra paths can fit noise. To weigh the lower residual against the
extra parameters, we use BIC~\cite{schwarz}. With $\operatorname{RSS}_K$
equal to twice the fitted value of $\mathcal L$ and known
$\sigma^2>0$, we select $K$ to minimize
\begin{equation}
\operatorname{score}(K)=\frac{2\operatorname{RSS}_K}{\sigma^2}
+4K\log(2M).
\label{eq:bic}
\end{equation}
Each path adds two coordinates and a complex gain. We use natural
logarithms and include the zero fit at $K=0$. We cap $K$ at
$\min\{8,N-1,\lfloor(2M-1)/4\rfloor\}$. With the minimizing count
$\widehat L$, the fitted channel is
$\widehat{\bm h}=\sum_{k=1}^{\widehat L}\widehat c_k
\bm a(\widehat r_k,\widehat u_k)$.

\begin{figure*}[!t]
\centering
\includegraphics[trim=0 2bp 0 6bp,clip,width=.92\textwidth]{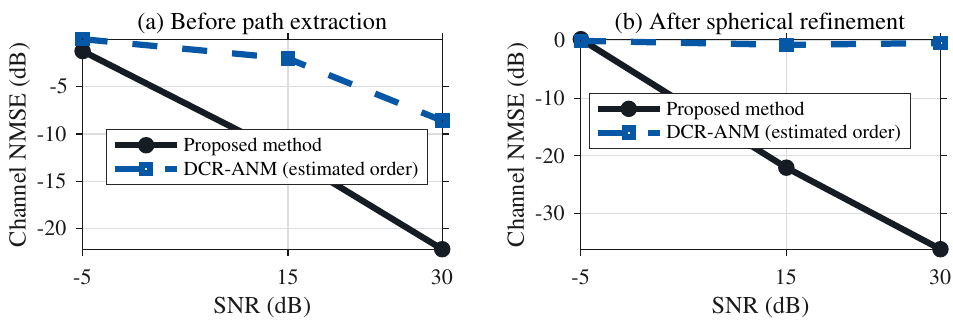}
\caption{Normalized mean-square channel error (NMSE) versus signal-to-noise ratio (SNR) for two paths with $N=M=20$.
(a) Initial channel estimates before path extraction. (b) Estimates after path extraction,
BIC count selection, and spherical refinement. Each mean uses 50 paired trials.}
\label{fig:accuracy}
\end{figure*}

\begin{figure*}[!b]
\centering
\includegraphics[trim=0 2bp 0 5bp,clip,width=.92\textwidth]{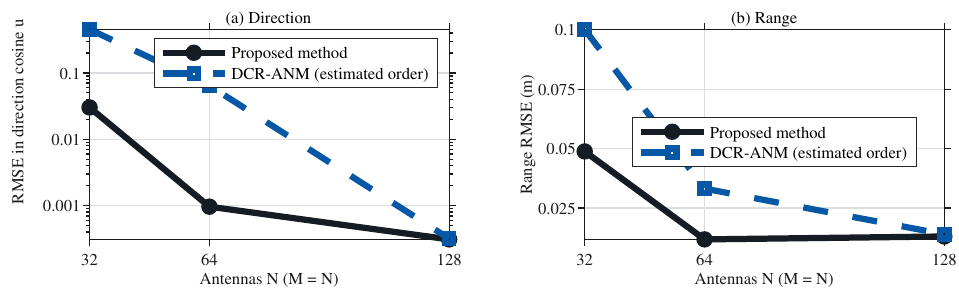}
\caption{Root-mean-square error (RMSE) in direction cosine and range after spherical refinement with $M=N$ and two paths. At $N=32,64,128$, the proposed method returned two paths in all 20 trials per size. The DCR-ANM results use 8, 6, and 14 trials, respectively. The range interval is $[0.4,0.7]$~m at $N=32,64$ and $[0.988,1.729]$~m at $N=128$.}
\label{fig:localization}
\end{figure*}

\subsection{Path Count Estimation for DCR-ANM}
For a uniform array of spacing $d$ with the first antenna at the
origin, let $\omega=du/\lambda_c$ be the spatial frequency and
$\phi=d^2(1-u^2)/(2\lambda_c r)$ the chirp rate.
DCR-ANM~\cite{xiyang} uses the Fresnel response
\begin{equation}
a_n^{\rm F}=e^{2\pi\ii n\omega}e^{-2\pi\ii n^2\phi}.
\end{equation}
DCR-ANM represents the quadratic factor in a DCR subspace of
dimension $P_{\rm DCR}$. Its angular SDP is independent of $L$.
The original extraction step~\cite[Algorithm~2]{xiyang} uses $L$
to recover the directions. In our adaptation, the same angular
solution initializes a phase-only spherical fit for each
admissible $K>0$. We compare valid fits and the zero-path
model by BIC.

In addition to the limits in Section~\ref{sec:sequential},
the waveform fit requires $P_{\rm DCR}K$ independent columns,
so $P_{\rm DCR}K\leq\rank(\bm B)\leq\min(M,N)$. Even then,
the fit can be rank deficient or too few directions may be
resolved. Paths at a common bearing share one angular waveform.
At fixed $u$, range is inversely proportional to $\phi$.
The same small chirp-rate error therefore causes a larger
range error for a more distant source.

\begin{figure*}[!t]
\centering
\includegraphics[trim=0 5bp 0 9bp,clip,width=.92\textwidth]{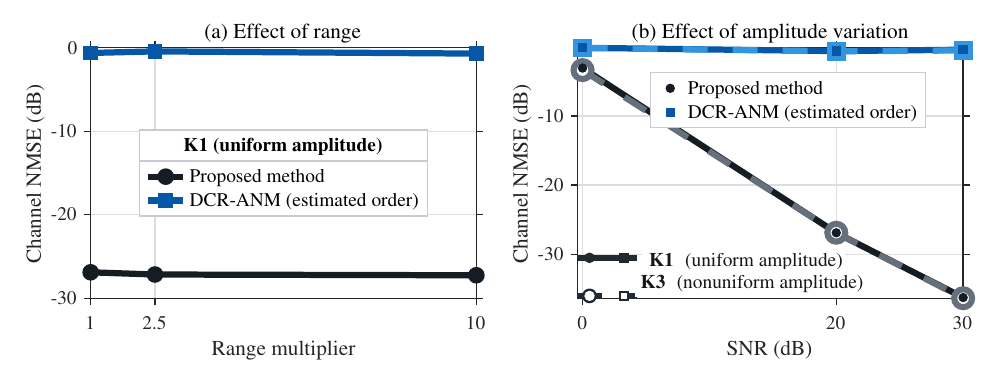}
\caption{Channel NMSE for (a) final K1 estimates as both range
limits are scaled at 20~dB SNR and (b) native estimates on paired
K1 (solid) and K3 (dashed) data. The proposed method uses the
specified amplitude law. The native DCR-ANM fit uses K1 in both
cases.}
\label{fig:model}
\end{figure*}

\begin{figure}[!tb]
\centering
\includegraphics[trim=0 2bp 0 6bp,clip,width=\columnwidth]{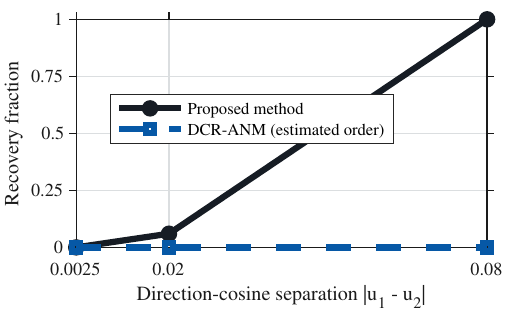}
\caption{Fraction of resolved path pairs versus direction-cosine
separation $\Delta u:=|u_1-u_2|$ over 50 trials, with
$r_1=r_2=0.60$~m and $u_{1,2}=0.3\pm\Delta u/2$. Both estimated paths must satisfy~\eqref{eq:recoverygate} under one-to-one matching.}
\label{fig:resolution}
\end{figure}

The \emph{initial} estimate precedes path extraction. The
\emph{native} estimate follows each method's count selection and
fit. For the \emph{final} estimate, both methods refit the spherical
model at fixed count in the same box. On K3 data this lets DCR-ANM
account for relative amplitude variation.

\section{Numerical Study}\label{sec:results}
\begin{figure*}[!b]
\centering
\includegraphics[trim=0 1bp 0 6bp,clip,width=.92\textwidth]{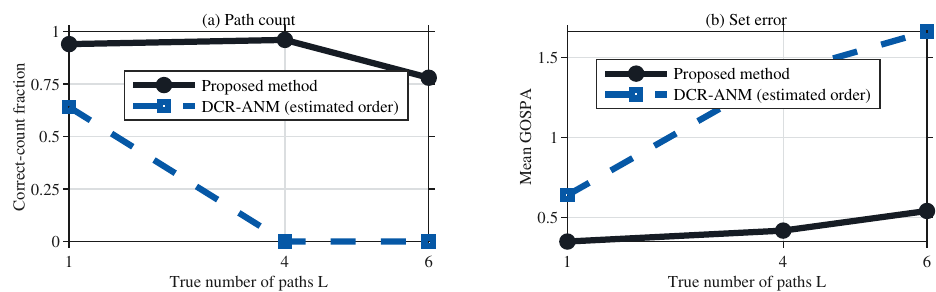}
\caption{Effect of the path count on (a) the fraction of correct counts and (b) the mean normalized GOSPA score. The DCR-ANM waveform fit admits at most two paths for $M=20$ and $P_{\rm DCR}=10$.}
\label{fig:order}
\end{figure*}

\begin{figure*}[!t]
\centering
\includegraphics[trim=0 2bp 0 4bp,clip,width=.92\textwidth]{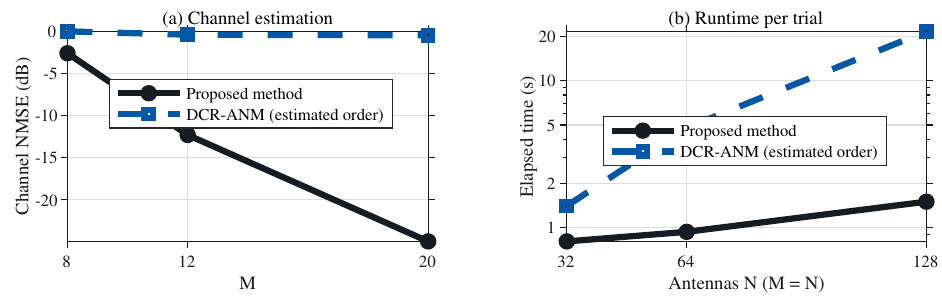}
\caption{(a) Final channel NMSE for $N=20$ antennas and three
paths at 20~dB SNR (50 paired trials per setting).
(b) Median runtime for $M=N$ and two paths over 20 paired
trials per size, including count selection and fitting
before the common spherical refinement.}
\label{fig:resources}
\end{figure*}

\begin{figure}[!tb]
\centering
\includegraphics[trim=0 4bp 0 0bp,clip,width=\columnwidth]{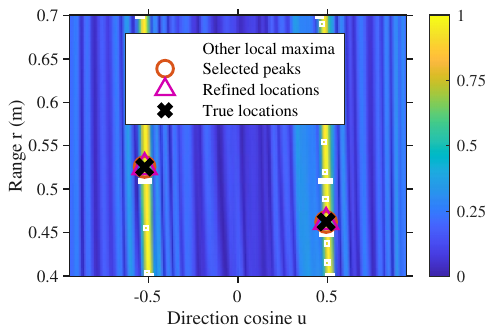}
\caption{Magnitude of the normalized dual polynomial $|\Psi_j|$ in a
noiseless K1 example with $N=M=48$. An interior-point solver
provides the dual vector. Given $L=2$, we select the two
peaks marked by orange circles. White circles mark other
maxima, triangles the refined locations, and crosses the true
locations.}
\label{fig:dualreadout}
\end{figure}

Figures~\ref{fig:accuracy}-\ref{fig:resources} compare the proposed
method with our estimated-order adaptation of DCR-ANM. Both
methods select the path count using~\eqref{eq:bic}.
Figure~\ref{fig:dualreadout} illustrates how peaks of
the dual polynomial can provide initial estimates of
the path locations in a noiseless setting with a
known path count.

\subsection{Evaluation}

We ran the experiments in MATLAB Online (R2026b Update~2).
For the 30 noisy settings, we use 50 paired trials per setting
except in the array-size sweep, which uses 20 per size.
Some settings reuse seeds. Unless varied, a half-wavelength uniform linear array
with $N=M=20$ receives two
phase-only paths at 100~GHz. Ranges from the first antenna lie in
$[0.4,0.7]$~m, spanning the Rayleigh distance of 0.54~m. Angles lie in
$[20^\circ,160^\circ]$. We draw ranges and direction cosines
uniformly over their intervals, with pairwise direction-cosine
separation above 0.05 except in the resolution tests. The entries of $\bm B$ have magnitude
$1/\sqrt N$ and independent uniform phases on $[0,2\pi)$. Except in Table~\ref{tab:gainerrors}, we draw the path
magnitudes uniformly from $[0.6,1.4]$ and their
phases independently and uniformly from $[0,2\pi)$
before normalizing the total gain power.
We set $\sum_\ell|c_\ell|^2=1$ and use a signal-to-noise ratio
(SNR) of 20~dB, where
\begin{equation}
\mathrm{SNR}=10\log_{10}\!\left(\frac{\norm{\bm B\bm h}_2^2}{M\sigma^2}\right).
\label{eq:snr}
\end{equation}

The proposed method uses degrees $(P,Q)=(6,4)$ and a sampled relative
atom-error target of $10^{-5}$. The base K1 geometry requires 128
patches and has maximum sampled relative error $3.88\times10^{-6}$.
For the base array and search region, the numerical upper
bounds on the uniform absolute error from~\eqref{eq:mesherror}
are $3.97\times10^{-5}$ for K1 and $4.09\times10^{-5}$ for K3,
rounded upward. On the $81\times401$ grid uniform in $(\xi,u)$
used to initialize the fit, let $G=81\cdot401$ and let $g_{\max}$
be the largest $\|\bm B\bm a(r,u)\|_2$. We set
\begin{equation}
\lambda=g_{\max}\max\!\left\{1.1\sigma\sqrt{\log(G/0.01)},\,
10^{-12}\norm{\bm y}_2\right\}.
\label{eq:lambdacal}
\end{equation}
DCR-ANM uses a chirp subspace of dimension
$P_{\rm DCR}=10$ learned from 2000 uniformly spaced
chirp rates and the noise-dependent regularization
parameter prescribed in~\cite[Theorem~2]{xiyang}. We solve its angular SDP over the full circle using SDPT3 through CVX~\cite{sdpt3,sdpt3sqlp,cvx,cvxgraph}. Both final fits use the physical search box.

We average normalized mean-square channel error (NMSE),
$\norm{\widehat{\bm h}-\bm h}_2^2/\norm{\bm h}_2^2$, in linear
units before converting to decibels. A zero-path fit contributes
one. Location root-mean-square errors (RMSEs) use valid fits with
the correct count. We pair paths by minimum total squared error
in direction cosine and inverse range, each normalized by its
search width. In the assignment used for the score below,
recovery requires the correct count and every true path
matched to a distinct estimate satisfying
\begin{equation}
\left(\frac{\widehat u-u}{s_u}\right)^2+
\left(\frac{\widehat r-r}{s_r}\right)^2<1.
\label{eq:recoverygate}
\end{equation}
For each true path we set $s_u,s_r$ to three times the respective
square roots of the local Cram\'er-Rao variance bounds with unknown gains.
If a bound is nonfinite or nonpositive, we use 0.02 in
direction cosine or 0.25~m in range. In the resolution tests
we cap the tolerance in the varied coordinate at one quarter
of the separation. The range tolerance can exceed the search
width, so a match alone need not imply a small range error.

We use a normalized score based on generalized optimal
subpattern assignment (GOSPA)~\cite{gospa}. We minimize the
sum of the left side of~\eqref{eq:recoverygate} for matched
pairs and $1/2$ per unmatched path in either set, then take
the square root. The scales depend on the true paths, so the
score need not be symmetric. We average it over all trials.

Both methods returned finite channel estimates in all
1410 paired trials. Under the prescribed iteration
budget, the proposed method achieved a median relative
gap bound of 0.503. No trial certified the $10^{-4}$
target. This bound measures the remaining uncertainty
in the SDP objective and does not directly quantify
the channel estimation error.

\subsection{Channel Accuracy and Localization}
The proposed method has lower mean NMSE than DCR-ANM
in all 30 settings before path extraction and in 29 after
the final refinement.
At 15 and 30~dB SNR, its initial NMSEs are $-12.30$ and $-22.18$~dB
versus $-2.05$ and $-8.60$~dB for DCR-ANM (Fig.~\ref{fig:accuracy}(a)).
After path extraction, count selection, and refinement,
the respective NMSEs are $-22.07$ and $-36.24$~dB for the
proposed method and $-0.74$ and $-0.42$~dB for DCR-ANM
(Fig.~\ref{fig:accuracy}(b)). At 30~dB, the proposed method selects two paths in 98\%
of trials. DCR-ANM yields no valid two-path fit at this
SNR, so BIC selects at most one path.
At $-5$~dB the final NMSE is 0.25~dB for the proposed method
and $-0.04$~dB for DCR-ANM.

At $N=32,64,128$, the proposed method returns two paths
in every trial, compared with 40\%, 30\%, and 70\% for
DCR-ANM. Figure~\ref{fig:localization} shows each method's
RMSE on its own correct-count trials. In a separate paired
comparison using the 8, 6, and 14 trials where both counts
are correct, the proposed method reduces range RMSE by
51\% and 80\% at $N=32$ and $64$, respectively. At $N=128$
the paired range errors are comparable.

\subsection{Curvature and Relative Amplitude}
Moving the range interval outward weakens the phase variation due to
curvature. When both endpoints increase by a factor of ten,
the proposed method achieves a channel NMSE of $-27.25$~dB
(Fig.~\ref{fig:model}(a)), but its conditional range RMSE grows from
0.095 to 1.37~m. Over the same sweep, the mean relative error of the
Fresnel model in the noiseless measurements falls from
$1.04\times10^{-2}$ to $1.06\times10^{-4}$. The final DCR-ANM NMSE
changes little, from $-0.62$ to $-0.69$~dB.

At 30~dB, the proposed method gives native NMSEs of $-36.24$~dB
for K1 and $-36.34$~dB for K3 (Fig.~\ref{fig:model}(b)).
The native DCR-ANM fit uses K1 on both data sets and gives
$-0.42$ and $-0.54$~dB, respectively.

\subsection{Resolving and Counting Paths}
At equal ranges, the proposed method resolves both paths in 6\% of
the scenes at a direction-cosine separation of 0.02. Recovery rises
to 100\% at 0.08 and falls to zero at 0.0025 (Fig.~\ref{fig:resolution}).
DCR-ANM resolves no pairs at these separations.

For two paths at $u_1=u_2=0.3$, we search $[0.4,1.6]$~m
and set $r_1=0.45$~m and $r_2/r_1\in\{1.05,1.5,3\}$.
At each ratio the proposed method achieves a final NMSE
below $-24$~dB yet resolves at most 2\% of the pairs.
The nearly aligned measured responses make their sum
easier to estimate than their individual ranges.

As the path count increases from one to six, mean GOSPA rises
from 0.35 to 0.54 for the proposed method and from 0.64 to 1.66
for DCR-ANM (Fig.~\ref{fig:order}). The proposed method selects
the correct count in 94\%, 96\%, and 78\% of trials with one,
four, and six paths, respectively. With six paths, the mean
NMSE is $-15.15$~dB. Four trials in which the method selects
eight paths account for 62\% of the total linear NMSE. With
$M=20$ outputs and $P_{\rm DCR}=10$ chirp coefficients per path,
DCR-ANM can return at most two paths. Its GOSPA score therefore
includes missed paths in all four- and six-path scenes.

\begin{table}[t]
\centering
\caption{Channel and path errors versus gain ratio at 20~dB SNR for
the proposed method and DCR-ANM. Each entry uses all
50 paired trials after spherical refinement.}
\label{tab:gainerrors}
\footnotesize
\setlength{\tabcolsep}{3.4pt}
\begin{tabular}{@{}c rr rr@{}}\toprule
Gain ratio & \multicolumn{2}{c}{Channel NMSE (dB)} &
\multicolumn{2}{c}{Mean GOSPA score}\\
\cmidrule(lr){2-3}\cmidrule(l){4-5}
(dB) & \shortstack{Proposed\\method} & DCR-ANM &
\shortstack{Proposed\\method} & DCR-ANM\\\midrule
0 & $-26.77$ & $-0.58$ & 0.362 & 1.065\\
18 & $-26.82$ & $-0.86$ & 0.313 & 1.032\\
30 & $-26.64$ & $-0.87$ & 0.731 & 0.991\\
\bottomrule
\end{tabular}
\end{table}

At fixed SNR and total gain power, increasing the gain ratio
$20\log_{10}(\max_\ell|c_\ell|/\min_\ell|c_\ell|)$ from 18 to 30~dB
changes the NMSE of the proposed method by only 0.18~dB but raises its mean GOSPA
from 0.313 to 0.731 (Table~\ref{tab:gainerrors}). Missing a weak
path has little effect on the combined channel.

\subsection{Measurement Budget and Runtime}
Figure~\ref{fig:resources}(a) considers three paths
and $N=20$ antennas. As $M$ increases from 8 to 20,
the proposed method improves its final NMSE from
$-2.60$ to $-24.94$~dB. With $P_{\rm DCR}=10$,
DCR-ANM admits at most $\lfloor M/10\rfloor$ paths.
The proposed method also achieves lower NMSE before
path extraction at all three measurement budgets.
At $M=20$, for example, the initial NMSEs are
$-12.85$ and $-3.64$~dB for the proposed method
and DCR-ANM, respectively.

As $N=M$ grows from 32 to 128, the patch count rises from
256 to 6452. The proposed method updates at most 24 patches.
At 32, 64, and 128 antennas, its median times are 0.80, 0.93,
and 1.50~s versus 1.41, 4.78, and 21.70~s for DCR-ANM
(Fig.~\ref{fig:resources}(b)). The proposed method has a lower
median runtime in 27 of 30 settings. The exceptions are
$M=12$ with three paths and $M=N=20$ with four or six paths.
In these three cases the median times are 1.07, 1.26,
and 1.28~s for the proposed method and 0.82, 0.77,
and 0.76~s for DCR-ANM, respectively.

For the runtime comparison in Fig.~\ref{fig:resources}(b),
both methods were evaluated sequentially on a Linux server
equipped with an Intel Xeon Platinum 8488C processor,
with MATLAB configured to use eight computational threads.
For a fixed array configuration and search region,
the proposed method constructs the Chebyshev
representation once and reuses it across channel
realizations. Our DCR-ANM implementation constructs
the chirp basis in each trial. The reported medians
therefore characterize repeated channel estimation.
The initial construction can be costly for large arrays.

\subsection{A Noiseless Dual-Polynomial Example}\label{sec:dualexperiment}
To examine the location information in the dual polynomial,
we use a separate noiseless K1 example with $N=M=48$ and
$\lambda=10^{-3}\norm{\bm y}_2g_{\max}$. An interior-point
solver uses 88 of 822 patches. We evaluate~\eqref{eq:dualpoly}
at $\bm q_{\rm all}$ from~\eqref{eq:dualscale}. The full SDP
gap bound is $5.32\times10^{-6}$, above the $10^{-6}$ target.

In Fig.~\ref{fig:dualreadout}, the two bright bands indicate
directions with large $|\Psi_j|$. Each band contains several local
maxima along the range axis. Counting these maxima would overestimate
the number of paths. Given $L=2$, we refine the peaks found on a
$41\times41$ mesh per patch and select the two strongest distinct
peaks. Their range errors are 0.229 and 0.101~mm. Joint refinement
using~\eqref{eq:vp} reduces the residual norm to $1.53\times10^{-10}$
times the measurement norm.

\section{Conclusion}\label{sec:conclusion}
A large aperture can require thousands of local models even for a
channel with only a few paths. The proposed method uses this disparity
to reduce the cost of near-field channel estimation. The receiver
represents the entire search region once, uses the residual to
select patches for moment updates, and fits the exact spherical
model without knowing the path count. A dual bound quantifies the
remaining uncertainty in the SDP objective.

At moderate and high SNR, the proposed method achieved
lower channel error than our estimated-order adaptation of
DCR-ANM. For repeated channel estimation with a reusable array
representation, the proposed method achieved lower
median processing times across all tested array sizes. For paths at a common bearing, we could estimate
the channel accurately even when the ranges were difficult
to resolve. This suggests designing combiners that preserve
differences in wavefront curvature.

\appendices
\section{Approximation and Prediction Bounds}\label{app:perturbation}

\begin{proof}[Proof of Proposition~\ref{prop:analytic}]\hypertarget{proof:analytic}{}
Since $d_n^2\ge(1-|x_n|\xi)^2>0$ on the compact search box,
both models extend analytically to a complex neighborhood of each
patch containing a product of Bernstein ellipses. The contour
bound~\cite{trefethen} gives
$\norm{\bm c^\star_{j,pq}}_2\le4H\rho_s^{-p}\rho_v^{-q}$.
Let $S_{\rm tail}$ be their sum over $p>P$ or $q>Q$.
Since $|T_pT_q|\le1$, we have $\epsilon_j\le\eta+S_{\rm tail}$.
Summing the two geometric tails gives~\eqref{eq:ellipsebound}.

At the $m$ Gauss nodes $\cos\vartheta_k$, $\vartheta_k=(2k+1)\pi/(2m)$,
$0\le k<m$, we have $\cos(m\vartheta_k)=0$ and
$\cos((2m\pm p)\vartheta_k)=-\cos(p\vartheta_k)$. Thus each higher
mode vanishes or agrees up to sign with one lower mode. This holds
in both coordinates, so each omitted term contributes to at most
one retained coefficient. In exact arithmetic, $\eta\le S_{\rm tail}$, so
$\epsilon_j\le2S_{\rm tail}\to0$ geometrically as $P,Q\to\infty$.
\end{proof}

If the relative error is uniformly bounded by $\epsilon_{\rm rel}$,
then $\epsilon_j\leq\epsilon_{\rm rel}\sup_\Omega\|\bm a(r,u)\|_2$.
For~\eqref{eq:mesherror}, bilinear interpolation averages the
corner errors with nonnegative weights summing to one. Its norm
is therefore at most $E_{\rm mesh}$. Interpolation in $s$ and $v$
adds at most $\Delta_s^2L_{ss}/8$ and $\Delta_v^2L_{vv}/8$,
respectively. Set $A=d_n^{-\chi}$. For $z\in\{\xi,u\}$,
subscripts $z$ denote partial derivatives. We have
\[
\begin{aligned}
 |a_{n,zz}|\le{}& |A_{zz}|+2k_c|A_z\Delta_{n,z}|\\
 &+A(k_c|\Delta_{n,zz}|+k_c^2|\Delta_{n,z}|^2).
\end{aligned}
\]
Use $\Delta_{n,u}=-x_n/d_n$ and
$\Delta_{n,\xi}=x_n^2(1-u^2)/[d_n(1-x_nu\xi+d_n)]$.
Differentiating once more and using $d_n\ge1-|x_n|\xi$
bounds each term. If $B_\xi$ bounds $\|\partial_\xi^2\bm a\|_2$,
we may take
\[
 L_{ss}=h_{\xi,j}^2 B_\xi+
 \sum_{p,q}\|\bm c_{j,pq}\|_2\,p^2(p^2-1)/3
\]
since $\max_{[-1,1]}|T_p''|=p^2(p^2-1)/3$.
The analogous formula in $u,q$ gives $L_{vv}$.

Integrating the atom error against the variation measure $|\mu_j|$, summing over patches, and applying $\norm{\bm B}_2$ gives~\eqref{eq:measurementerror}. The penalties cancel in the residual expansion~\eqref{eq:objectiveerror}. The continuous objectives attain their minima by weak-* compactness of total-variation balls, continuity of synthesis, and lower semicontinuity of total variation. Comparison with the zero measure bounds each minimizer's mass by $R$ and residual norm by $\norm{\bm y}_2$. Applying the expansion with each minimizer's own residual gives~\eqref{eq:valuebound}.

Let $\widehat\mu,\widetilde\mu$ minimize $F,\widetilde F$, respectively, and put $E=\delta R\norm{\bm y}_2+\delta^2R^2/2$. With $\widehat{\bm q}=\bm y-\bm B\mathcal A\widehat\mu$, optimality implies
\begin{equation}
\lambda(\norm{\mu}_{\TV}-\norm{\widehat\mu}_{\TV})
\geq\ip{\widehat{\bm q}}{\bm B\mathcal A(\mu-\widehat\mu)}.
\end{equation}
Expanding the quadratic residual therefore gives
$F(\mu)-F(\widehat\mu)\geq\norm{\bm B\mathcal A(\mu-\widehat\mu)}_2^2/2$.
Since $F(\widetilde\mu)-F(\widehat\mu)\leq2E$, the triangle inequality yields
\begin{equation}
\norm{\bm B\widetilde{\mathcal A}\widetilde\mu-\bm B\mathcal A\widehat\mu}_2
\leq\delta R+2\sqrt E.
\end{equation}
This controls predictions at the receiver. Components in the nullspace
of $\bm B$ remain unobserved.

\section{Moment Relaxation and Dual Bounds}\label{app:representation}

For~\eqref{eq:sdp}, $\bm T_j=\bm I_D$, $\tau_j=1$, and $\bm z_j=0$ give a strictly feasible point, hence strong duality. The trace penalty makes feasible sublevel sets compact, giving attainment. For the residual $\bm r=\bm y-\sum_j\bm A_j\bm z_j$, stationarity of $\tfrac12\|\bm r\|_2^2-\ip{\bm q}{\bm r}$ gives $\bm q^\star=\bm r^\star$.

\begin{proof}[Proof of Theorem~\ref{thm:relaxation}]\hypertarget{proof:relaxation}{}
For a path of gain $c\ne0$, write $\bm f=\bm f(\alpha,\beta)$
and set $\bm p=[\bm f^T,e^{-\ii\arg c}]^T$.
Average $|c|\bm p\bm p^H$ over $(\pm\alpha,\pm\beta)$.
The upper block is real even Toeplitz with trace $|c|$,
and the last diagonal entry is $|c|$. All four choices give
the same $c\bm C_j\bm f$. For a general measure, integrate
these blocks against $|\mu_j|$ with $c=\dd\mu_j/\dd|\mu_j|$ almost everywhere.
This feasible point has penalty $\lambda\|\mu\|_{\TV}$, so
$p_{\rm SDP}\leq p_{\rm app}$. If $\bm T_j=\bm0$, then $\bm z_j=\bm0$.

Conversely, for each nonzero block, suppress $j$ and write~\eqref{eq:representable} as
$\bm T=\bm V\bm W\bm V^H$ with harmonic columns in $\bm V$ and
$\bm W=\diag(w_k)\succ0$. By~\eqref{eq:sdp},
$\bm z\in\operatorname{range}(\bm T)$ and
$\bm z^H\bm T^\dagger\bm z\leq\tau$. Taking
$\bm b=\bm W^{1/2}(\bm V\bm W^{1/2})^\dagger\bm z$
gives $\|\bm W^{-1/2}\bm b\|_2^2=\bm z^H\bm T^\dagger\bm z$ and hence
\begin{equation}
\begin{aligned}
\bm z&=\bm V\bm b,~ \sum_k\frac{|b_k|^2}{w_k}\leq\tau,\\
\sum_k|b_k|&\leq\sqrt{\tau\tr\bm T}\leq\tfrac12(\tr\bm T+\tau).
\end{aligned}
\end{equation}
The second line follows by Cauchy-Schwarz and the arithmetic-geometric
mean inequality. In each patch, assign gain $b_k$ to the location
given by~\eqref{eq:patchmap} with $(s,v)=(\cos\alpha_k,\cos\beta_k)$.
By~\eqref{eq:harmonicmap}, this preserves the prediction without
increasing the penalty. Thus $p_{\rm app}\le p_{\rm SDP}$.
\end{proof}

\begin{proof}[Proof of Proposition~\ref{prop:dualtransfer}]\hypertarget{proof:dualtransfer}{}
Let $\bm M$ be the average of $\bm f\bm f^H$ over the four sign
choices $(\pm\alpha,\pm\beta)$. Then $\tr\bm M=1$ and
$\bm M\in\operatorname{range}(\mathcal T)$. By~\eqref{eq:dual},
$\bm H_j\succeq\bm g_j\bm g_j^H/(2\lambda)$, so the adjoint
equality gives
$\lambda/2=\langle\bm H_j,\bm M\rangle\ge
\bm g_j^H\bm M\bm g_j/(2\lambda)$.
Since cosine is even, all four sign choices give the same
$\bm C_j\bm f$ in~\eqref{eq:harmonicmap} and hence the same
correlation $\bm f^H\bm g_j=(\bm C_j\bm f)^H\bm B^H\bm q$.
Thus $\bm g_j^H\bm M\bm g_j=|\bm f^H\bm g_j|^2\leq\lambda^2$,
proving~\eqref{eq:approxcorr}.
By Cauchy-Schwarz and~\eqref{eq:uniformerror}, the spherical
correlation differs by at most $\delta\|\bm q\|_2$.
Adding this term to~\eqref{eq:approxcorr} gives~\eqref{eq:dualerror}.
Rescaling restores the bound $\lambda$.
\end{proof}

\section{Symmetry Reduction and Patch Bounds}\label{app:solverproofs}

\begin{proof}[Proof of Proposition~\ref{prop:parity}]\hypertarget{proof:parity}{}
Each $\bm T_j$ commutes with both reversals and is block diagonal in the orthonormal basis $[\bm S_0,\ldots,\bm S_3]$. Since $\bm C_j=\bm C_j\bm S_0\bm S_0^T$, averaging a feasible block of~\eqref{eq:sdp} over the reversals preserves its objective and replaces $\bm z_j$ by $\bm S_0\bm S_0^T\bm z_j$. In this basis, with the scalar coordinate unchanged, positivity is exactly~\eqref{eq:reducedcones}. The inverse orthogonal transformation gives the converse.
\end{proof}

For Fig.~\ref{fig:dualreadout} the interior-point solver uses a
real equivalent. With $\bm T_{j0}=\bm S_0^T\bm T_j\bm S_0$ and
$\bm Y=[\operatorname{Re}\bm\zeta_j,\operatorname{Im}\bm\zeta_j]$,
replace $\bm\zeta_j$ by $\bm Y$ and $\tau_j$ by a symmetric
$2\times2$ matrix of trace $\tau_j$ in~\eqref{eq:reducedcones}.
By the Schur complement, both forms require
$\operatorname{range}(\bm Y)\subseteq\operatorname{range}(\bm T_{j0})$
and $\tr(\bm Y^T\bm T_{j0}^\dagger\bm Y)\leq\tau_j$.

\begin{proof}[Proof of Theorem~\ref{thm:patchgauge}]\hypertarget{proof:patchgauge}{}
The closed set $\mathcal V$ contains $\bm e_0$. Positivity
gives $|v_i|\le1$, hence compactness. Maximize $\ip{\bm g_j}{\bm z_j}$
over positive semidefinite blocks in~\eqref{eq:sdp} with
$(\tr\bm T_j+\tau_j)/2\leq1$. Its dual minimizes a multiplier
$\nu\geq0$ under~\eqref{eq:dual} for patch $j$ with $\nu$
in place of $\lambda$. A small positive multiple of the identity
gives strict primal feasibility, so the dual attains the maximum
value. Increasing $\nu$ by $h>0$ preserves feasibility by adding
$h\bm I_D/2$ to $\bm H_j$. Thus the patch constraint holds
exactly when the maximum is at most $\lambda$.

For $m_{00}=m_j[0,0]>0$, write
$\bm T_j=m_{00}\mathcal T(\bm v)$. The block is positive
semidefinite exactly when $\tau_j\ge0$ and
$\bm z_j=\sqrt{\tau_j}\bm T_j^{1/2}\bm x$ for some
$\|\bm x\|_2\le1$. Maximizing over $\bm x$ gives
$\sqrt{\tau_j\bm g_j^H\bm T_j\bm g_j}$. Under
$Dm_{00}+\tau_j\le2$, $\sqrt{m_{00}\tau_j}$ is at most $1/\sqrt D$,
attained at $Dm_{00}=\tau_j=1$. Since $\bm g_j=\bm S_0\bm g_{j0}$,
this proves~\eqref{eq:patchgauge}. For $m_{00}=0$, positivity
forces $\bm T_j=\bm0$ and $\bm z_j=\bm0$. Finally, the entries of
$\mathcal T(\bm v)$ have magnitude at most one, giving
$\bm g_j^H\mathcal T(\bm v)\bm g_j\leq\|\bm g_j\|_1^2$.

Each mesh atom with unit-modulus gain gives a unit-cost block
by Theorem~\ref{thm:relaxation}. Maximizing over the gain phase
and the mesh yields $\pi_j(\bm q)\leq\rho_j(\bm q)$.
Thus $\pi_j(\bm q)>\lambda$ rules out dual feasibility.
\end{proof}

For Fig.~\ref{fig:dualreadout} we tighten the bound on omitted
patches. Put $\bm F_{bi}=\bm S_b^T\mathcal T(\bm e_i)\bm S_b$,
$\bm F_b(\bm v)=\sum_{i=0}^{D-1}v_i\bm F_{bi}$, and
$f_i=\bm g_{j0}^H\bm F_{0i}\bm g_{j0}$. Matrices from the dual
of~\eqref{eq:patchgauge} give a checkable upper bound.

\begin{proposition}\label{prop:witness}
For positive semidefinite matrices $\bm Z_b$ of the corresponding block sizes, define
\begin{align}
U_j^{\rm patch}={}&f_0+\sum_b\langle\bm Z_b,\bm F_{b0}\rangle\nonumber\\
&+\sum_{i=1}^{D-1}\left|f_i+\sum_b\langle\bm Z_b,\bm F_{bi}\rangle\right|.
\label{eq:witness}
\end{align}
Then $D\rho_j(\bm q)^2\leq U_j^{\rm patch}$.
\end{proposition}
\begin{proof}[Proof of Proposition~\ref{prop:witness}]\hypertarget{proof:witness}{}
For feasible $\bm v$, add the nonnegative terms $\langle\bm Z_b,\bm F_b(\bm v)\rangle$ to $f_0+\sum_{i\geq1}f_iv_i$, then use $|v_i|\leq1$. Maximization preserves the bound.
\end{proof}

We symmetrize $\bm Z_b$ and shift its diagonal until a Cholesky
test succeeds. We use the smaller of $\bar\rho_j$ and
$\sqrt{U_j^{\rm patch}/D}$ after rounding allowances, reverting
to $\bar\rho_j$ if verification fails.

\begin{proof}[Proof of Theorem~\ref{thm:working}]\hypertarget{proof:working}{}
Extending the restricted primal by zeros preserves $U$.
Gauge homogeneity makes $\gamma\bm q_{\mathcal W}$ dual feasible,
so weak duality gives~\eqref{eq:fullbounds}. If all omitted gauges
are at most $\lambda$ at a restricted optimum, $\bm q_{\mathcal W}$
itself is feasible. Restricted strong duality then proves optimality
for the full SDP.
\end{proof}

\section{Closed-Form ADMM Updates}\label{app:admm}
Stack patches $j\in\mathcal W$ in a fixed order. For $k=0,\ldots,3$,
let $\bm K_k\bm m=\vecop(\bm S_k^T\mathcal T(\bm m)\bm S_k)$,
where $\vecop$ stacks columns. Let $\bm n$ collect the counts
$n_{ab}$ of absolute lags $(a,b)$ in $\mathcal T(\bm m)$.
With indicator $\mathbf1$, orthogonality gives
\begin{equation}
\begin{aligned}
\sum_{k=0}^3\bm{K}_k^T\bm{K}_k&=\diag(\bm n),\\
n_{ab}&=(2-\mathbf1_{a=0})(2-\mathbf1_{b=0})(F_s-a)(F_v-b).
\end{aligned}\label{eq:momentmetric}
\end{equation}
For each block use a positive semidefinite copy $\bm V_{jk}$,
scaled dual $\bm U_{jk}$ and penalty $\rho>0$. Put
$\bm R_{jk}=\bm V_{jk}-\bm U_{jk}$. Stack the first $n_0$ entries
of the last columns of $\bm R_{j0}$ in $\bm d$. Define
$\bm A=[\bm A_j\bm S_0]_{j\in\mathcal W}$,
$\bm G_\rho=\bm A\bm A^H+2\rho\bm I_M$ and
$\bm\nu_j=\sum_{k=0}^3\bm K_k^T\vecop(\operatorname{Re}\bm R_{jk}^{\rm top})$,
where $\mathrm{top}$ selects the moment block. Stacking the
$\bm\zeta_j$ in $\bm\zeta$ gives
\begin{align}
\bm\zeta&=\bm d+\bm A^H\bm G_\rho^{-1}(\bm y-\bm A\bm d),\label{eq:zupdate}\\
\bm m_j&=\diag(\bm n)^{-1}\bm\nu_j-\frac{\lambda}{2\rho}\bm e_0,\label{eq:mupdate}\\
\tau_j&=\operatorname{Re}[\bm R_{j0}]_{n_0+1,n_0+1}-\frac{\lambda}{2\rho}.\label{eq:tauupdate}
\end{align}
Woodbury's identity gives~\eqref{eq:zupdate}, with $2\rho$ from
the two off-diagonal blocks. In~\eqref{eq:mupdate}, $n_{00}=D$
cancels the trace factor. The same solve yields the residual
$\bm r=\bm y-\bm A\bm\zeta=2\rho\bm G_\rho^{-1}(\bm y-\bm A\bm d)$
without a second multiplication by $\bm A$.
Let $\bm X_{jk}$ denote the updated blocks in~\eqref{eq:reducedcones}
and $\Pi_+$ the projection that sets negative eigenvalues to zero.
With relaxation $\kappa\in(0,2)$, the next iterates,
denoted by the superscript $+$, are
\begin{align}
\overline{\bm X}_{jk}&=\kappa\bm X_{jk}+(1-\kappa)\bm V_{jk},\nonumber\\
\bm V_{jk}^+&=\Pi_+(\overline{\bm X}_{jk}+\bm U_{jk}),\nonumber\\
\bm U_{jk}^+&=\bm U_{jk}+\overline{\bm X}_{jk}-\bm V_{jk}^+.
\label{eq:coneupdate}
\end{align}
For $\bm y=\bm 0$, the zero solution is optimal. Otherwise
we divide $\bm y$ and $\lambda$ by $\|\bm y\|_2$ for ADMM
and undo the scaling before fitting paths. With the scaled
$\lambda$, we set $\kappa=1.6$ and start at
$\rho=\max\{\lambda\sqrt{DM},10^{-3}\}$. We check residual balance
every 25 updates and rescale duals when $\rho$ changes~\cite{boyd}.
New patches start with zero copies and duals.
\bibliographystyle{IEEEtran}
\bibliography{references}
\end{document}